\documentclass[12pt, reqno]{article}
\usepackage{authblk}
\usepackage[margin=1in]{geometry}
\RequirePackage{amsthm,amsmath,amsfonts,amssymb}
\usepackage{array}
\RequirePackage{natbib}
\RequirePackage[colorlinks,citecolor=blue,urlcolor=blue]{hyperref}
\usepackage{booktabs,longtable}
\usepackage{tabularx}
\usepackage{multirow}
\usepackage{threeparttable}
\usepackage{graphicx}
\graphicspath{{./}{figures/}{../figures/}}
\usepackage{xcolor}
\usepackage{soul}
\usepackage{epstopdf}
\usepackage[inline]{enumitem}
\usepackage{bm}
\usepackage{algorithm}
\usepackage{algpseudocode}
\usepackage{setspace}
\usepackage{tikz}
\usetikzlibrary{arrows.meta,positioning,calc,decorations.pathreplacing}

\begin{document}

\title{SIGNET: A Signed Network Spectral Clustering Method for 
Proteomic Module Discovery in Alzheimer’s Disease}

\author[1]{Zongyue Teng}

\author[2,3]{Hailey A.\ Adegboye}

\author[2,4,5]{Timothy J.\ Hohman}

\author[2,4,5,6]{Angela L.\ Jefferson}

\author[1,2,4,*]{Dandan Liu}

\author[1,2,4,*]{Panpan Zhang}

\affil[1]{Department of Biostatistics, Vanderbilt Health, Nashville, 
TN, USA}

\affil[2]{Vanderbilt Memory \& Alzheimer's Center, Nashville, TN, USA}

\affil[3]{Medical Scientist Training Program, Vanderbilt University 
School of Medicine, Nashville, TN, USA}

\affil[4]{Department of Neurology, Vanderbilt Health, Nashville, TN, 
USA}

\affil[5]{Vanderbilt Alzheimer's Disease Research Center, Nashville, 
TN, USA}

\affil[6]{Department of Medicine, Vanderbilt Health, Nashville, TN, 
USA}

\affil[*]{Correspondence:
	 \href{mailto:dandan.liu@vumc.org}{Dandan Liu},
	\href{mailto:panpan.zhang@vumc.org}{Panpan Zhang}}
	
\maketitle
	
\begin{abstract}
Signed networks arise naturally in many biomedical applications, 
where both positive and negative relationships contain distinct and 
important biological information. However, most existing community 
detection methods either ignore edge signs or rely on transformations 
that do not adequately preserve negative correlation interpretation, 
potentially obscuring meaningful structure. In this paper, we propose 
SIGNET, a spectral clustering framework for signed, weighted networks 
that directly incorporates both positive and negative edge 
information through the signed 
Laplacian. We further develop silhouette score-based strategies for 
selecting the number of clusters, including a data-driven 
silhouette-gap criterion. Through extensive simulations, we 
demonstrate that SIGNET achieves robust and accurate clustering 
performance across a range of network configurations, including 
varying signal strengths, cluster sizes, and structural 
heterogeneity. Compared with existing approaches, SIGNET exhibits 
improved stability in cluster number selection and more reliable 
recovery of underlying modular structure. We further apply SIGNET to 
a protein-protein co-expression network from the Vanderbilt Memory 
and Aging Project. The identified modules are biologically coherent 
and capture biological processes relevant to Alzheimer’s disease, 
highlighting the practical utility of SIGNET in high-dimensional 
biomedical studies. An R package, SIGNET, is publicly available to 
support implementation.

\bigskip


\end{abstract}

\doublespacing

\section{Introduction}
\label{sec:intro}

Co-expression network analysis offers a powerful framework for
translating high-dimensional molecular data into interpretable
biological insights by representing molecular entities as nodes and
their pairwise co-expression relationships as weighted edges. Analysis
of these networks can identify groups of entities with coordinated
expression patterns that form biologically coherent modules or suggest
shared regulatory mechanisms. Originally developed in the social
sciences~\citep{wasserman1994social, ouyang2020clique}, network 
analysis is now widely
used in biological research, with applications in
genomics~\citep{barabasi2004network, chuang2007network},
neuroscience~\cite{bullmore2009complex, sporns2016modular}, and
multi-omics~\citep{stelzl2005ahuman, yeger2015human}. In Alzheimer's 
disease (AD) research, co-expression analysis of plasma proteomic 
data has been increasingly used to identify protein modules 
associated with disease-related biological 
pathways~\citep{heo2025large, 
huang2025plasma, zhang2018integrated}. Plasma proteomics offers 
several practical advantages for large-scale biomarker studies, 
including minimal invasiveness, relatively low cost, and the ability 
to quantify thousands of proteins simultaneously from a single blood 
sample~\citep{hye2006proteome, guo2013plasma, 
jiang2022large,	adegboye2025lcms, strelnikova2025blood}. Studies 
using high-throughput platforms such as SomaScan and Olink have 
demonstrated that plasma protein signatures capture both central and 
peripheral processes implicated in AD~\citep{heo2025large}, 
including amyloid and tau pathology~\citep{shi2019discovery}, 
neuroinflammation~\citep{huang2025plasma}, and vascular
injury~\citep{tokuoka2024plasma}. These developments have created 
new opportunities to use co-expression network analysis to 
characterize the coordinated biological processes underlying AD 
pathogenesis and progression.

Co-expression networks typically use Pearson’s correlation to 
quantify pairwise relationships among nodes, naturally yielding both 
positive and negative edges. However, many widely used network analysis methods do not fully preserve information carried by negative 
correlations. For example, weighted gene co-expression network 
analysis (WGCNA) and related approaches commonly take absolute values, 
set negative correlations to zero, or transform correlations to the 
nonnegative interval $[0,1]$~\citep{langfelder2008wgcna, 
botia2017anadditional, hou2021kmodule}. Although these strategies 
simplify network construction, they discard information about 
antagonistic or opposing expression patterns. Emerging evidence 
suggests that negative correlations can represent biologically 
meaningful relationships in gene and protein expression 
data and may contribute to identifying distinct functional 
modules~\citep{zeng2010maximization, dai2019csuwgcna}. Consequently, 
ignoring or inadequately modeling negative edges may impair module 
detection and limit biological 
interpretability. These limitations motivate the development of network analytic methods that explicitly incorporate both positive and negative 
connections.

Recent methodological advances in signed network clustering include
extensions of modularity-based community detection that accommodate 
both positive and negative links~\citep{gomez2009analysis, 
traag2009community, esmailian2015community}. For example, the widely 
used Louvain algorithm was originally developed for unsigned
networks, but can be adapted to signed
networks through an appropriate transformation of edge weights or
the use of a signed extension of the modularity 
function~\citep{blondel2008fast}.
The spinglass algorithm uses a statistical-mechanics
formulation that allows positive and negative edges to contribute
differently to community structure~\citep{traag2009community}. 
Despite their 
practical utility, modularity-based methods generally involve 
non-convex optimization and can be sensitive to initialization and 
tuning parameters that govern the relative contributions of positive and
negative edges, such as the weighting parameter~$\lambda$ considered
by~\citet{traag2009community}. They may also be
affected by the well-known ``resolution limit,'' which can cause small
but biologically meaningful modules to be merged into larger
communities~\citep{fornito2016fundamentals}.

Spectral methods offer a promising alternative to modularity-based 
approaches. In signed networks, these methods use the signed graph 
Laplacian to construct continuous, low-dimensional embeddings that 
reflect both coordinated and opposing relationships among nodes. 
Although the theoretical foundation of signed spectral analysis has 
been well established~\citep{kunegis2010spectral}, its extension to 
multiple module detection has not been fully developed. Prior 
research has primarily focused on the connection between the signed 
Laplacian and graph-cut objectives, with less attention to its 
application to general network clustering. Furthermore, empirical 
evidence regarding the performance of signed spectral clustering 
under varying signal strengths, module sizes, and structural 
heterogeneity remains limited. Applications to proteomic 
co-expression networks are also limited, with WGCNA remaining the 
predominant analytical framework~\citep{huang2025plasma, 
shi2021replication}.

Determining the number of modules is another fundamental challenge 
in co-expression network analysis. In conventional approaches such 
as WGCNA, the inferred network structure may be influenced by 
user-specified parameters, including the soft-thresholding power and 
minimum module size~\citep{langfelder2008wgcna, wang2014improving, 
melo2024reassessing, ruan2010ageneral, singlan2025anew}. This issue 
is particularly important in spectral clustering, where the 
specified number of modules directly determines both the dimension 
of the spectral embedding and the resulting partition. A commonly 
used approach is the eigen-gap heuristic, which selects the number 
of modules by identifying a pronounced separation between 
consecutive eigenvalues of the graph 
Laplacian~\citep{ng2002spectral}. Its reliability, however, depends 
on the presence of a clear spectral gap, which may be obscured when 
modular signals are weak or edge-weight distributions 
overlap~\citep{von2007atutorial}. Additionally, in signed networks, 
positive and negative edges impose competing similarity and 
opposition constraints on the spectral embedding, so multiple 
embedding directions may have similar eigenvalues even when 
meaningful modular structure is present. These considerations 
suggest that eigen-gap-based selection can be unstable in signed 
networks and motivate a more direct and robust criterion for 
determining the number of modules.

To address these challenges, we develop SIGNET, a spectral clustering
framework for module discovery in signed co-expression networks. This work makes three main contributions. First, we adapt
signed-Laplacian spectral embedding for module discovery in 
co-expression networks and formulate an end-to-end clustering
procedure that retains both coordinated and opposing expression
patterns among proteins. Second, we incorporate silhouette-based 
criterion for selecting the number of modules within the spectral 
clustering framework, providing a practical alternative to 
eigen-gap-based methods especially when the Laplacian spectrum lacks 
a clear separation. Third, we comprehensively evaluate SIGNET 
through simulations encompassing different signal strengths, numbers 
and sizes of modules, and edge-weight distributions, and demonstrate 
its practical utility through application to a plasma proteomic 
co-expression network in an AD cohort. An open-source R package, 
\href{https://github.com/zongyue-teng/SIGNET}{SIGNET}, is publicly
available to support reproducible implementation. 

The remainder of the manuscript is organized as follows. 
Section~\ref{sec:method} introduces the proposed signed network 
spectral clustering (SIGNET) method. Section~\ref{sec:sim} presents 
an extensive simulation study evaluating the performance of the 
proposed approach in comparison with competing methods under a 
variety of network configurations. Section~\ref{sec:app} presents a 
real-data application of SIGNET using plasma proteomic data from an 
AD cohort. Finally, Section~\ref{sec:dis} summarizes the main 
findings and discusses limitations which motivate directions for 
future research.

\section{Method}
\label{sec:method}

\subsection{Notations and Conventions}
\label{sec:notation} 

We first introduce the notations used throughout 
the manuscript. Let $G = (V, E)$ denote a signed, weighted, 
undirected network with $n = |V|$ nodes. The network is represented 
by its adjacency matrix $\bm{A} = (a_{ij}) \in \mathbb{R}^{n \times 
n}$, where $a_{ij} \in \mathbb{R}$ denotes the edge weight 
between nodes $i, j \in V$. Since the network is undirected and self-loops are not considered, 
$\bm{A}$ is symmetric with zero diagonal. 

In a protein-protein co-expression network, each node represents a 
protein, and the edge weight $a_{ij}$ reflects the co-expression 
relationship between proteins $i$ and $j$, quantified using the 
correlation defined below. Let $n$ denote the number of proteins and 
$m$ denote the number of participants, respectively. For $i = 1, 2, 
\ldots, n$, define $\bm{x}_i = (x_{i1}, x_{i2}, \ldots, 
x_{im})^{\top}$ as the abundance measurements of protein $i$ across 
the $m$ participants. A common approach to constructing the adjacency 
matrix $\bm{A}$ is to set $a_{ij} = \mathrm{cor}(\bm{x}_i, \bm{x}_j)$;
that is, the Pearson correlation between the abundance profiles of 
proteins $i$ and $j$.

Because correlation-based construction naturally produces both 
positive and negative values of $a_{ij}$, several transformations have been proposed. For example, one of the transformations implemented in WGCNA defines the adjacency as $[(a_{ij} + 1)/2]^{\beta}$, where the soft-thresholding 
power~$\beta$ is either specified by the user or chosen to 
approximate a scale-free network topology. This transformation maps 
all edge weights to non-negative values for downstream analysis.  
However, removing the sign of correlations may obscure the 
distinction between coordinated and opposing expression patterns, 
potentially leading to reduced biological interpretability and less 
accurate module characterization~\citep{langfelder2008wgcna}.

\subsection{SIGNET: Signed Network Spectral Clustering}
\label{sec:signet}

Building on the adjacency matrix $\bm{A}$ defined in
Section~\ref{sec:notation}, we introduce SIGNET, a signed network
spectral clustering method. The method uses the spectral analysis of
the signed graph Laplacian~\citep{kunegis2010spectral} to construct
a low-dimensional representation that reflects both coordinated
and opposing relationships among proteins. This formulation
enables SIGNET to perform clustering directly on the signed
co-expression network without transforming or thresholding the
correlation values, thereby preserving the original signed
structure of $\bm{A}$.

By construction, the signed graph Laplacian $\bm{L}$ is symmetric and positive semi-definite. 
Its quadratic form satisfies
\[
\bm{f}^{\top}\bm{L}\bm{f} = \frac{1}{2}\sum_{i,j} |a_{ij}|\left(f_{i} 
- \mathrm{sign}(a_{ij}) f_{j}\right)^2,
\]
and the associated Rayleigh quotient is given by
\[
\mathcal{R}(\bm{L}, \bm{f}) = 
\frac{\bm{f}^{\top}\bm{L}\bm{f}}{\bm{f}^{\top}\bm{f}},
\]
where $\bm{f} \in \mathbb{R}^n$ assigns a real-valued coordinate to 
each node; see Proposition S1 in 
Web Appendix B for a proof. Intuitively, $\bm{f}$ acts as 
an embedding function on the graph. More specifically, nodes with 
similar $f_i$ values are considered close in the embedding, while 
opposite values reflect inverse relationships. It is common to 
interpret $\bm{f}^{\top}\bm{L}\bm{f}$ as a penalty (Dirichlet 
energy). For positive correlations ($a_{ij} > 0$), the penalty $(f_i 
- f_j)^2$ encourages $f_i$ and $f_j$ to take similar values. For 
negative correlations ($a_{ij} < 0$), on the other hand, the penalty 
$(f_i + f_j)^2$ encourages opposite values. Thus, minimizing the 
Rayleigh quotient, which is equivalent to minimizing 
$\bm{f}^{\top}\bm{L}\bm{f}$ under a normalization constraint, 
promotes smoothness along positive edges while encouraging inverse 
alignment across negative edges. This structure yields embeddings 
that capture both co-expression and anti-correlated relationships 
among proteins.

The Courant-Fischer-Weyl min-max theorem establishes that 
minimizing the Rayleigh quotient corresponds to solving an eigenvalue 
problem. Specifically, the eigenvectors of $\bm{L}$ associated with 
the smallest non-trivial eigenvalues (subject to orthogonality 
constraints) are those that minimize $\mathcal{R}(\bm{L}, \bm{f})$. 
Together, these eigenvectors span a low-dimensional subspace in which 
the variation is smooth across positive edges and exhibits inverse 
alignment across negative edges. This subspace provides orthogonal 
directions that capture the fundamental structure of the signed 
network and serves as the basis for constructing the spectral 
embedding used for clustering.

In practice, to construct a stable, low-dimensional representation 
for clustering, SIGNET employs the normalized 
Laplacian~$\bm{L}_{\text{norm}}$~\citep{von2007atutorial}. To 
identify 
$K$ protein modules, we compute the first $K$ eigenvectors 
corresponding to the $K$ smallest non-trivial eigenvalues of 
$\bm{L}_{\text{norm}}$ and assemble them into an embedding matrix 
$\bm{U}_K \in \mathbb{R}^{n \times K}$. Each row of $\bm{U}_K$ is 
then normalized to unit length, yielding $\bm{Y}$, so that 
differences in scale across rows do not influence the clustering. The 
rows of $\bm{Y}$ provide $K$-dimensional latent representations of 
proteins, and applying the $k$-means algorithm to these rows 
partitions the proteins into $K$ modules~\citep{macqueen1967some}. 
By 
directly incorporating both positive and negative correlations, 
SIGNET produces biologically meaningful modules that capture not only 
co-expression patterns but also anti-correlation between 
proteins.

\subsection{Determining the Number of Modules}
\label{sec:Ksel} 

As described above, SIGNET applies $k$-means clustering to the 
spectral embedding, which requires the number of clusters $K$ as 
input. The choice of $K$ directly affects the resulting partition 
and, consequently, the biological interpretation of the identified 
modules. To select an appropriate value of $K$, we adopt the 
silhouette score~\citep{rousseeuw1987silhouettes}. For each protein 
$i$, let $d_{\text{win}}(i)$ denote its average distance to other 
proteins within the same module and $d_{\text{btw}}(i)$ denote the 
minimum average distance to proteins in any other module. The 
silhouette value is defined as
\[
s(i) = \frac{d_{\text{btw}}(i) - 
d_{\text{win}}(i)}{\max\{d_{\text{win}}(i), d_{\text{btw}}(i)\}},
\]
which takes values in $[-1, 1]$. Larger values indicate that the 
protein is well matched to its assigned module and poorly matched to 
neighboring modules. The average silhouette score over all proteins 
provides a global measure of clustering cohesion and separation. 
Because it directly evaluates the geometric quality of the clustering 
result, the silhouette score is naturally compatible with $k$-means 
and has been shown to perform favorably compared with 
alternative criteria across a wide range of 
scenarios~\citep{liu2003acomparative, arbelaitz2013extensive}.

Compared with spectral heuristics such as the eigen-gap
approach~\citep{ng2002spectral}, silhouette-based selection 
evaluates 
the quality of the resulting partition directly and may therefore 
provide greater robustness. The eigen-gap approach relies on a 
pronounced separation between consecutive eigenvalues of the graph 
Laplacian. In signed networks, however, positive and negative edge 
weights impose competing constraints through the Laplacian quadratic 
form $\bm{f}^{\top}\bm{L}\bm{f}$: positive edges penalize differences 
in the entries of~$\bm{f}$ and encourage similar values, whereas 
negative edges penalize agreement and favor opposite signs. 
Consequently, multiple embedding directions may attain similar 
Rayleigh quotients, blurring spectral separation even when meaningful 
modular structure is present. This phenomenon can make 
eigen-gap-based selection unstable, particularly when the within- and 
between-module edge-weight distributions overlap. In contrast, the 
silhouette score evaluates cohesion and separation directly in the 
embedding space without requiring a specific pattern in the Laplacian 
spectrum~\citep{teng2025when}. This property may provide more stable
module-number selection in complex or noisy networks. An illustrative
example of eigen-gap failure is provided in Web Appendix A.

Although the silhouette criterion evaluates the resulting 
partition directly, the maximum silhouette score can itself be 
sensitive to noise and closely connected 
subclusters~\citep{arbelaitz2013extensive, liu2010understanding}. To 
improve stability, we propose the silhouette-gap criterion. For each 
candidate value $k$, define the difference between consecutive 
average silhouette scores as
\[
\delta(k) = S(k + 1) - S( k ).
\]
The selected number of modules is
\begin{equation}
	\label{eq:gap}
	k_{\mathrm{opt}} = \arg\max_{k: \delta(k) < 0} 
	\left|\delta(k)\right|,
\end{equation}
which identifies the value of $k$ immediately preceding the largest
decrease in the average silhouette score. Conceptually, this
criterion is analogous to an elbow rule: it seeks a partition beyond
which increasing the number of modules produces the greatest
deterioration in clustering quality. Proposition S2 in
Web Appendix B provides sufficient conditions under which
the sample silhouette-gap selector recovers its population target.

Algorithm~\ref{alg:signet} presents SIGNET using silhouette-score maximization. The silhouette-gap variant is obtained by replacing
line~12 of Algorithm~\ref{alg:signet} with Equation~\eqref{eq:gap}. 
The empirical performance of the eigen-gap, silhouette-max, and 
silhouette-gap strategies is compared in Section~\ref{sec:sim}.

\section{Simulations}
\label{sec:sim}

\subsection{Data Generation and Simulation Setup}
\label{sec:datagen}

This section presents simulation studies based on synthetic network 
data to evaluate the performance of the proposed SIGNET method and competing approaches. Motivated by the real 
data application in Section~\ref{sec:app}, the network size was fixed 
at $n = 2{,}000$, while the true number of clusters varied across 
$K_{\text{true}} \in \{5, 10, 20\}$.

Both balanced and imbalanced cluster structures were considered. In 
the balanced setting, all clusters contained the same number of 
nodes. For example, when $K_{\text{true}} = 5$, each cluster 
consisted of $400$ nodes. In the imbalanced setting, one cluster was 
assumed to be substantially larger than the others, while the 
remaining clusters were of equal size. Specifically, when 
$K_{\text{true}} = 5$, the largest cluster contained $1{,}600$ nodes 
and each of the remaining four clusters contained $100$ nodes; when 
$K_{\text{true}} = 10$, the largest cluster contained $1{,}100$ nodes 
and each of the remaining nine clusters contained $100$ nodes; and 
when $K_{\text{true}} = 20$, the largest cluster contained $1{,}050$ 
nodes and each of the remaining nineteen clusters contained $50$ 
nodes.

All networks were generated as fully connected graphs. Signed, 
weighted networks were considered, where within-cluster edge weights 
were drawn from $\mathrm{Unif}(-0.2, 0.8)$. To vary the 
difficulty of the clustering task, the between-cluster edge weights 
were generated under different levels of overlap with the 
within-cluster distribution: substantial overlap with $w_{\text{btw}} 
\sim \mathrm{Unif}(-0.3, 0.6)$; moderate overlap with $w_{\text{btw}} 
\sim \mathrm{Unif}(-0.5, 0.4)$, and minimal overlap with 
$w_{\text{btw}} \sim \mathrm{Unif}(-0.8, 0.1)$. 

Each scenario was replicated $100$ times. The proposed SIGNET method 
can be implemented in our R package, 
\href{https://github.com/zongyue-teng/SIGNET}{SIGNET}, which is 
publicly available on GitHub. The simulation scripts, together with 
the random number generation settings for reproducibility, are 
provided in the online supplements.

\subsection{Comparison Methods and Performance Measures}
\label{sec:competing}

The primary simulation comparison included five approaches: SIGNET
with the number of modules selected by the eigen-gap heuristic,
SIGNET with the maximum average silhouette score (silhouette-max),
SIGNET with the silhouette-gap criterion, signed 
WGCNA~\citep{langfelder2008wgcna}, and the spinglass 
algorithm~\citep{traag2009community}. All five
approaches were evaluated under every simulation scenario described
in Section~\ref{sec:datagen}.

The three SIGNET variants used the same signed-Laplacian embedding and
$k$-means clustering procedure and differed only in the criterion used
to select $K$: eigen-gap, silhouette-max, or silhouette-gap. For 
signed WGCNA, the adjacency matrix was constructed using $[(a_{ij} + 1) / 2]^{\beta}$, where the 
soft-thresholding power~$\beta$ was selected to approximate a 
scale-free network topology~\citep{langfelder2008wgcna}. The default
WGCNA procedure did not identify a suitable power in every simulation
replicate. In such cases, we selected the candidate power that most
closely approximated the recommended scale-free topology criterion.
The minimum module size was set to~$1$ in the primary analysis to
avoid imposing a minimum cluster-size constraint that was absent from
the other methods. Because this choice can produce small or singleton
modules, we also examined the sensitivity of the WGCNA results to
larger minimum module sizes in an additional analysis. The spinglass
algorithm was included because it is a modularity-based community
detection method that can directly accommodate both positive and
negative edge weights~\citep{traag2009community}.

Table~\ref{tab:methods} summarizes the five approaches. None requires the true number of modules to
be supplied as input. However, they differ in how the number of
modules is determined and in whether negative edges are retained
explicitly during module detection.

We also conducted additional analyses to assess other commonly used
network constructions and clustering algorithms. For WGCNA, we
evaluated the unsigned transformation~$|a_{ij}|$ and the signed-hybrid
transformation~$\max\{0,a_{ij}\}$ in addition to the signed
transformation used in the primary 
comparison~\citep{langfelder2008wgcna}. These alternative WGCNA 
constructions produced results similar to those obtained with signed 
WGCNA, and thus are omitted. We also evaluated the Louvain 
algorithm~\citep{blondel2008fast}, which was originally developed 
for 
unsigned networks, after applying either the absolute-value 
transformation~$|a_{ij}|$ or truncating negative edges
as~$\max\{0,a_{ij}\}$. Both transformations removed the explicit
distinction between positive and negative edges and produced
consistently poor clustering performance in the considered
simulation settings. Consequently, the transformed Louvain results
were not included in the primary comparison. Additionally, the signed 
block model was considered~\citep{doreian2009partitioning}. However, 
it was not computationally feasible at the simulated network size. In 
a preliminary experiment, a single replicate did not finish 
within~$48$ hours on a machine equipped with an Apple M4 Max 
processor and 36~GB of memory. The signed block model was therefore 
not evaluated across the full set of simulation scenarios and was 
excluded from the primary comparison.

Clustering performance was evaluated using two primary measures.
First, we recorded the proportion of the $100$ simulation replicates, 
in which the estimated number of modules equaled the true value
$K_{\mathrm{true}}$. Second, we calculated the adjusted Rand 
index~\citep[ARI,][]{hubert1985comparing}, which measures agreement 
between
the estimated and true cluster assignments while adjusting for
agreement expected by chance. An ARI of~$1$ indicates exact agreement,
values near~$0$ indicate agreement comparable to chance. Computation 
time was also recorded to compare the computational demands of the 
primary approaches.

\subsection{Simulation Results}
\label{sec:sim_res}

\begin{figure}[htbp]
	\centering
	\includegraphics[width=\linewidth]{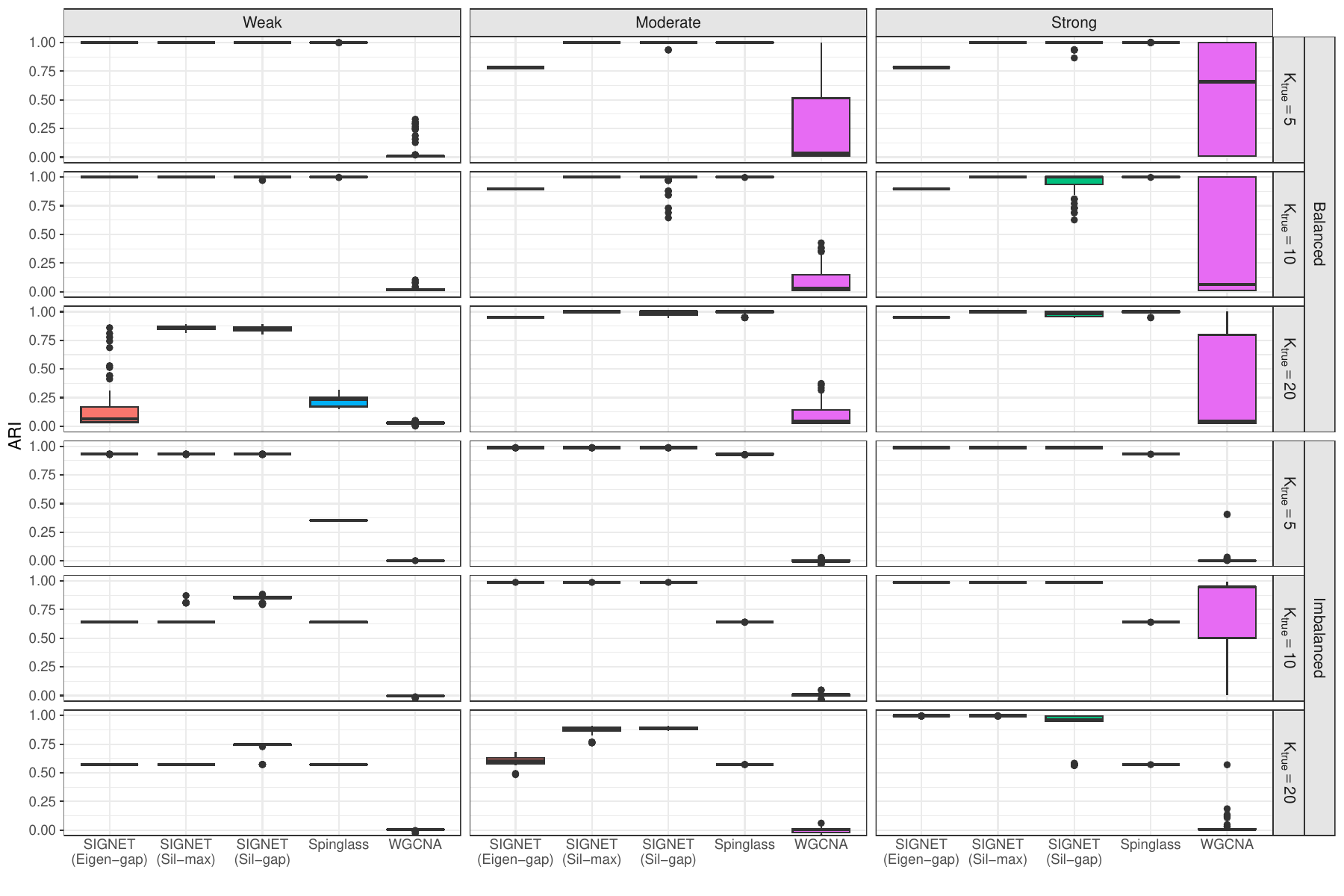}
	\caption{Side-by-side boxplots of ARI based on $100$ simulation 
		replicates for $n = 2{,}000$ under different cluster 
		configurations. Within-cluster edge weights are generated 
		from 
		$\mathrm{Unif}(-0.2, 0.8)$, while between-cluster edge 
		weights 
		vary across three regimes: weak ($\mathrm{Unif}(-0.3, 
		0.6)$), 
		moderate ($\mathrm{Unif}(-0.5, 0.4)$), and strong 
		($\mathrm{Unif}(-0.8, 0.1)$). In the imbalanced setting, the 
		largest cluster contains $1{,}600$, $1{,}100$, or $1{,}050$ 
		nodes 
		when $K_{\text{true}} = 5$, $10$, or $20$, respectively.}
	\label{fig:ari}
\end{figure}

Figure~\ref{fig:ari} summarizes clustering performance in terms of 
ARI across the considered algorithms: SIGNET with $K$ selected using 
the eigen-gap heuristic (eigen-gap), the maximum silhouette score 
(sil-max), and the silhouette-gap approach (sil-gap), as well as the 
spinglass algorithm and WGCNA. When clusters are of balanced size and 
the signal strength is strong or moderate, SIGNET (sil-max) and the 
spinglass algorithm achieve nearly perfect clustering performance 
across different values of $K_{\text{true}}$. However, SIGNET 
(sil-max) is substantially more computationally efficient than 
spinglass, as shown in Table~\ref{tab:time}. The overall performance 
of SIGNET (sil-gap) is also close to perfect on average, although a 
few outliers are observed when the number of clusters is small. 
Further investigation indicates that these outliers are 
primarily attributable to inaccuracy in selecting the number of 
clusters $K$. For example, under the moderate signal regime 
with $K_{\text{true}} = 10$, lower ARI values ranging from 
$0.64$ to $0.97$ correspond to instances where the silhouette-gap 
criterion selected $K$ from $11$ to $20$. SIGNET (eigen-gap) remains 
competitive, albeit slightly less accurate 
than SIGNET (sil-max), SIGNET (sil-gap), and spinglass. As the 
signal strength becomes weaker, SIGNET (sil-max), SIGNET (sil-gap), SIGNET (eigen-gap), and 
the spinglass algorithm all perform very well when $K_{\text{true}}$ 
is small. However, when $K_{\text{true}}$ increases to $20$, the 
performance of SIGNET (eigen-gap) and spinglass deteriorates 
noticeably, whereas SIGNET (sil-max) and SIGNET (sil-gap) continue to 
achieve strong clustering performance.

Comparatively, WGCNA shows poor and highly variable performance, 
even under strong signal conditions. Further investigation shows that 
WGCNA rarely identifies the correct number of clusters when the 
signal is strong and fails to recover the correct $K$ under moderate 
or weak signal regimes; see Figure S1 in 
Web Appendix C. Moreover, the WGCNA results contain a 
substantial number of singleton modules, which are included in the 
ARI calculation and consequently lead to considerable performance 
degradation. The emergence of singleton modules is mainly attributable to 
the setting of the minimum module size to $1$. In WGCNA, modules are 
identified through hierarchical clustering followed by a dynamic tree 
cut procedure. When the minimum module size is set to a very small 
value, small branches of the dendrogram may be treated as separate 
modules, leading to the formation of singleton clusters when data are 
noisy~\citep{langfelder2008wgcna}. To assess the impact of this 
effect, we conducted an additional set of experiments using the same 
simulated data and identical parameter settings, except that the 
minimum module size was set to $10$. The corresponding results are 
reported in Figure S2 in Web Appendix D. Under 
this modification, WGCNA exhibits noticeable improvement, 
particularly when the signal strength is stronger and 
$K_{\text{true}}$ is relatively small. Nevertheless, its 
overall performance remains inferior to SIGNET and the other 
competing methods considered in this simulation study.

We note that the comparison presented here may not fully reflect 
the intended biological use of WGCNA. In the standard WGCNA 
pipeline, an additional step computes module eigengenes (or 
eigenproteins), which are then used to merge closely related 
modules based on correlations between these module-level 
summaries. This merging step relies on the original expression 
matrix $\bm{x} \in \mathbb{R}^{m \times n}$. However, the present 
simulation study generates the ground-truth structure directly 
through the adjacency matrix $\bm{A} \in \mathbb{R}^{n \times 
	n}$, which controls both the true cluster membership and the 
signal strength of edges. Because the original expression data 
$\bm{x}$ are not generated in this design, the module-merging 
step of the WGCNA pipeline cannot be applied.

When clusters are imbalanced and the signal strength is strong or 
moderate, all three variants of SIGNET, SIGNET (eigen-gap), SIGNET 
(sil-max) and SIGNET (sil-gap), achieve nearly perfect 
clustering performance. In comparison, the spinglass algorithm also 
performs well in these settings, but primarily when the number of 
clusters is small (e.g., $K_{\text{true}} = 5$). As the signal 
strength weakens (still under $K_{\text{true}} = 5$), 
the performance of SIGNET (eigen-gap), SIGNET (sil-max), and SIGNET 
(sil-gap) shows only a modest decline, indicating relative robustness 
to reduced separation between clusters. However, the performance 
of the spinglass algorithm deteriorates substantially under weak 
signals, suggesting greater sensitivity to noise and overlap in edge 
weights. As the number of clusters increases, a clear divergence in 
performance emerges among the SIGNET variants. Both SIGNET (sil-max) 
and SIGNET (sil-gap) maintain strong and stable performance, 
particularly when the signal strength is moderate or strong. In 
contrast, the performance of SIGNET (eigen-gap) deteriorates 
remarkably under weak signals, which reflects the instability of 
eigen-gap-based model selection in more challenging settings. 

Importantly, SIGNET (sil-gap) consistently outperforms competing 
methods when the signal strength is weak and the number of clusters 
is large, highlighting its advantage in challenging settings where 
between-cluster edge weights substantially overlap with the 
within-cluster distribution. In addition, SIGNET (sil-gap) 
demonstrates enhanced robustness under nonstandard edge-weight 
distributions, including skewness and the presence of outliers, as 
shown by additional simulations in Web Appendix E. 
Specifically, we fixed the within-cluster edge weights to follow 
$\mathrm{Unif}(-0.2, 0.8)$ and considered two additional scenarios 
for the between-cluster edge weights: (1) a skewed distribution, 
where weights were generated from $\mathrm{Beta}(0.5, 1)$ and 
transformed to the range $[-0.2, 0.8]$; and (2) an 
outlier-contaminated setting, where weights were drawn from 
$\mathrm{Unif}(-0.5, 0.4)$, with approximately $20\%$ of edges 
replaced by values from $\mathrm{Unif}(0.8, 1)$. Under these 
settings, particularly when $K_{\text{true}}$ is large 
(e.g., $K_{\text{true}} = 20$), SIGNET (eigen-gap) exhibits 
substantial performance degradation. However, SIGNET (sil-gap) 
performs comparably to SIGNET (sil-max) under balanced cluster 
structures, and obviously outperforms both SIGNET (eigen-gap) and 
SIGNET (sil-max) when cluster sizes are imbalanced; see 
Figure S3 in Web Appendix E for more details.

Across all simulation settings with imbalanced clusters, WGCNA 
performs poorly overall, with low variability and a persistent 
failure to recover the correct cluster assignments. Its performance 
improves only in limited scenarios, such as when $K_{\text{true}} = 
10$ under strong signal conditions, but remains inferior to the 
proposed SIGNET approaches. A further investigation reveals that high 
ARI values in these settings are often driven by the correct 
identification of the largest cluster. When this dominant cluster is 
well recovered, ARI can remain high even if nodes from smaller 
clusters are incorrectly classified, and the estimated number of 
clusters is incorrect. On the other hand, low ARI values typically 
arise when the largest cluster is fragmented into multiple smaller 
clusters, which substantially degrades clustering accuracy. However, 
this pattern is less evident in other scenarios, 
particularly when the signal strength is weaker or when 
$K_{\text{true}}$ is either larger or smaller, where clustering 
performance is generally poor. This observation persists even when 
the minimum module size is increased to $10$ or set to match the 
true minimum cluster size used in data generation (e.g., $100$ for 
$K_{\text{true}} = 10$ and $50$ for $K_{\text{true}} = 20$ under 
imbalanced settings). Additional details are provided in 
Web Appendix D.

We conclude this section with several remarks on performance 
evaluation. We adopt ARI as the primary metric for assessing 
clustering performance due to its widespread use and its ability to 
quantify agreement between estimated and true cluster assignments 
while correcting for chance. Although other metrics could be 
considered, ARI provides a stable and interpretable measure that is 
particularly suitable for comparing clustering results across 
different methods and simulation settings. We also note that 
clustering performance is usually closely related to the 
accuracy of selecting the number of clusters $K$. These results 
are reported separately in Web Appendix C. However, the 
accuracy of $K$ selection alone should not be used as a surrogate 
for clustering performance. Our simulations demonstrate that ARI 
values can remain high even when $K$ is misspecified, particularly 
in the presence of a dominant cluster that is correctly identified. 
This observation highlights the importance of evaluating clustering 
performance using robust metrics like ARI rather than relying solely 
on the correct selection of $K$.

\section{Application}
\label{sec:app}

\subsection{Study Cohort}
\label{sec:vmap}

The Vanderbilt Memory and Aging Project (VMAP) is an observational 
study of older adults based at Vanderbilt University Medical Center 
in Tennessee, studying, among other things, the interface between 
vascular and neurologic health with 
aging~\citep{jefferson2017lower}. 
At enrollment, participants were required to be at least $50$ years 
of age with English proficiency, adequate auditory and visual acuity, 
and a reliable study partner. VMAP study eligibility was determined 
based on medical history and record review and a detailed clinical 
interview. Prospective participants were excluded from VMAP for 
having a history of conditions known to increase significantly 
confound neuropsychological or brain imaging outcomes, including 
major psychiatric illness (i.e., 
schizophrenia, bipolar, or a psychiatric condition severe enough to 
require prior hospitalization), neurological illness (e.g., stroke, 
epilepsy, multiple sclerosis, Parkinson's disease, dementia), or head 
injury with loss of consciousness for more than $5$ minutes. 
Additional exclusion criteria included magnetic resonance imaging 
(MRI) contraindications, heart failure, or a systemic or terminal 
illness determined to affect follow-up examination participation. 
Participants completed a comprehensive evaluation, 
including but not limited to a fasting blood draw, clinical 
interview with medical history and medication review, and 
neuropsychological assessment.

At baseline, participants underwent fasting venous blood draw, and 
samples were stored as previously 
described~\citep{jefferson2016vmap, osborn2019cerebrospinalfluid}. 
These blood draws consistently 
occurred in the morning per study protocol to minimize diurnal 
variation effects on plasma protein levels. The study protocol 
required all samples to be received by the laboratory within two 
hours following blood draw. Plasma was separated from whole blood by 
centrifugation at $2{,}000$ g and 4${}^{\circ}$C for $15$ minutes and 
stored in ten $0.5$ mL aliquots. After processing and preparation, 
samples were stored at $-$80${}^{\circ}$C. Plasma protein levels were 
quantified using the Olink Explore 3072 platform, and samples were 
run across three batches, with four plates per batch. Olink plasma 
protein levels are reported as Normalized Protein eXpression (NPX) 
values, an arbitrary unit for protein abundance used by Olink 
platforms on a $\log{2}$ scale.

Participants completed a comprehensive neuropsychological protocol 
assessing multiple cognitive domains, including language, information 
processing speed, executive function, visuospatial ability, and 
episodic memory. Motivated by our prior 
work~\citep{adegboye2026plasma}, the present study focuses on a 
composite measure of episodic memory. This composite was derived 
using a bi-factor latent variable model as described 
previously~\citep{kresge2018subclinical} and was constructed based 
on 
performance from the California Verbal Learning Test-II and the Biber 
Figure Learning Test. Table~\ref{tab:vmap} presents the demographic 
characteristics of the VMAP participants included in the subsequent 
analysis.

\subsection{Network Analysis}
\label{sec:net}

A protein-protein co-expression network was constructed using 
plasma protein abundance data from VMAP participants at baseline. Pairwise 
correlations were computed using complete observations among the 
$2{,}457$ Olink proteins. The resulting correlation matrix 
directly defines the network structure, where each entry represents 
the edge weight between a pair of proteins. The network has a mean 
edge weight of $0.15$ with a standard deviation of $0.19$, and 
approximately $11.14\%$ of edges are negative. The edge weights range 
from $-0.68$ to $0.98$.

Our simulation results suggest that SIGNET (sil-gap) performs 
consistently well and remains robust in complex settings, such as in 
the presence of outliers. Accordingly, we applied SIGNET (sil-gap) to 
the co-expression network for module detection. To estimate the 
number of modules, we considered candidate values $K \in \{2, 3, 
\ldots, 25\}$, where $K_{\mathrm{max}} = 25$ was chosen to provide a 
sufficiently broad search range for the number of modules, taking 
into account the number of modules typically observed in networks of 
similar size~\citep{huang2025plasma, shi2021replication}. The 
largest 
drop in the silhouette score occurred between $K = 12$ and $13$, so 
we chose $K = 12$ as the number of modules.  The resulting modules 
are indexed by $1, 2, \ldots, 12$.

Although WGCNA performs unsatisfactorily under most of our simulation 
settings, we include its application to the real co-expression data 
as a benchmark comparison. The implementation followed the standard 
WGCNA pipeline~\citep{langfelder2008wgcna}. Specifically, the 
transformed adjacency matrix was constructed using a 
soft-thresholding power of $\beta = 7$, selected to approximate a 
scale-free network topology~\citep{langfelder2008wgcna}. Our 
simulation results suggest that increasing the minimum module 
size can improve clustering accuracy. Accordingly, we set the 
minimum module size to $10$ based on prior 
studies~\citep{shi2021replication}. 
Under this specification, WGCNA identified $12$ modules that were 
characterized by different colors (e.g., turquoise, yellow and pink), 
including the grey module, which is interpreted differently from the 
others. Specifically, the grey module represents a collection of 
unassigned proteins that do not exhibit strong co-expression 
patterns, rather than a WGCNA-selected module.

\subsection{Results}
\label{sec:res}

\subsubsection{Enrichment Analysis and Biological Interpretation}
\label{sec:enrich}

We performed Gene Ontology-based pathway enrichment analysis to 
assess the biological relevance of modules identified by SIGNET 
with sil-gap~\citep{ashburner2000gene, consortium2025thegene}. All 
modules showed enrichment for coherent biological processes, with 
several modules aligning with pathways implicated in AD. In 
particular, M1 captured a broad set of processes including 
proteostasis, vesicle trafficking, immune signaling, and neuronal 
function, suggesting an integrative role across multiple AD-related 
mechanisms~\citep{zhang2024recent}. Modules M3, M4, M7, and M8 were 
mainly enriched for immune and inflammatory pathways, consistent with 
the well-established role of neuroinflammation in 
AD~\citep{huang2025plasma}. Module M6 was enriched 
for oxidative stress and redox-related processes, reflecting 
mitochondrial dysfunction and neuronal 
injury~\citep{zhang2024recent}. 
These results indicate that SIGNET (sil-gap) is able to identify 
biologically coherent modules that correspond to key processes 
underlying AD pathology. A detailed summary of enrichment pathways is 
provided in Web Appendix F: Table S1.

We next compare the $12$ modules identified by SIGNET (sil-gap) with 
those obtained from WGCNA. While the resulting modules are not 
directly comparable due to differences in methodology, several 
notable patterns of overlap are observed. As shown in 
Table~\ref{tab:overlap}, the largest modules from both 
methods, SIGNET (sil-gap) M1 and the WGCNA turquoise module, exhibit 
substantial overlap, sharing a large proportion of proteins 
($505$ out of $575$ from M1 and $723$ from turquoise, respectively). 
These modules capture highly consistent biological pathways, 
including proteostasis, vesicle trafficking, immune regulation, and 
synaptic \& neuronal processes, suggesting that they also share a 
common core set of biological processes. In addition, SIGNET 
(sil-gap) M8 largely overlaps with the blue module ($123$ out of 
$207$ proteins), with both modules primarily enriched for immune and 
inflammatory processes. Finally, proteins 
from the WGCNA yellow, green, and pink modules are largely classified 
into SIGNET (sil-gap) M6, which is primarily enriched for apoptotic 
regulation. These patterns reflect both agreement and differences 
between the two approaches in capturing co-expression structure. 
While WGCNA serves as a useful benchmark, the comparison suggests the 
distinct module organization identified by SIGNET (sil-gap).

A notable distinction between the two methods arises from the 
treatment of proteins assigned to the WGCNA grey module, which 
represents proteins that are not assigned to a biologically 
interpretable module. In contrast, SIGNET (sil-gap) redistributes a 
substantial proportion of these proteins into multiple coherent 
modules. Specifically, SIGNET (sil-gap) modules M3, M7, M9, M11, and 
M12 contain many proteins originally assigned to the WGCNA grey 
module and are enriched for biologically interpretable processes, 
including immune activation, signaling, and developmental pathways. 
These findings suggest that, by explicitly incorporating both 
positive and negative links during module detection, SIGNET can 
recover biologically meaningful co-expression structure. Thus, SIGNET 
provides a competitive and interpretable representation of the 
proteomic co-expression network.

\subsubsection{Hub-Protein Analysis of SIGNET Modules}
\label{sec:hub}

Identifying representative proteins within biologically coherent 
co-expression modules is of considerable interest in AD research, as 
these proteins may serve as candidate biomarkers associated with 
disease pathology and 
progression~\citep{zhang2018integrated,shi2021replication}. To 
further 
illustrate the downstream biological utility of SIGNET, we 
conducted an exploratory hub-protein analysis based on the identified 
modules. 

Specifically, for each module, we define a module-level summary 
measure, referred to as the module eigenprotein, based on a 
principal component representation~\citep{langfelder2007eigengene}. 
Let $\bm{X}_k \in \mathbb{R}^{n \times m_k}$ denote the protein 
expression matrix for module $k$, where $m_k$ is the number 
of proteins in the module. The module eigenprotein is defined as the 
first principal component score, $\bm{z}_k = \bm{X}_k 
\bm{v}_{k, 1}$, where $\bm{v}_{k, 1}$ is the leading eigenvector of 
$\bm{X}_k^\top \bm{X}_k$, capturing the dominant co-expression 
pattern within the module. For each protein, we then calculated its 
correlation with the corresponding module eigenprotein, analogous to 
the eigengene-based module membership measure commonly used in 
WGCNA~\citep{zhang2005general, langfelder2008wgcna}. Proteins with 
the 
largest absolute correlations, defined here as the top 5\% within 
each module, were considered hub proteins.

Several hub proteins identified by SIGNET (sil-gap) were not 
identified as hub proteins by WGCNA, either because they were 
assigned to the WGCNA grey module or because they did not rank among 
the top hub proteins within their respective WGCNA modules. Although 
negative correlations accounted for only approximately 11\% of all 
pairwise correlations in the network, many of these 
SIGNET-specific hub proteins exhibited higher-than-average 
proportions of negative associations; see Table~\ref{tab:hub}, which 
suggests that incorporating both positive and negative correlations 
during module detection may help identify biologically coherent 
modules for proteins with relatively complex correlation patterns.

Among these proteins, CNTN1 is particularly compelling because 
experimental evidence suggests that it aggravates neuroinflammation 
and cognitive deficits through microglia-astrocyte crosstalk, 
supporting its mechanistic relevance to AD-related 
neurobiology~\citep{li2023cntn1}. ADM has likewise been implicated 
in 
age-related memory loss, tau pathology, and progression from 
predementia to clinical AD~\citep{larrayoz2017adrenomedullin}. In 
addition, recent amyloid/tau-integrated proteomic analyses identified 
NTRK3 as a protein associated with AD-related cognitive 
decline~\citep{vilkaite2024integrating}. Although AKR1C4 has not 
been 
directly implicated in AD, its involvement in steroid, bile acid, and 
cholesterol metabolism suggests a potential connection to metabolic 
pathways disrupted in AD~\citep{baloni2020metabolic}.

We further examined the association between these hub proteins and 
episodic memory, adjusting for sex, age, 
race/ethnicity, ApoE-$\varepsilon 4$ carrier status, clinical 
diagnosis, education and Framingham stroke risk profile (FSRP) 
excluding the age points. ADM remained significantly associated with 
episodic memory ($\hat{\beta} = -0.062$, $\mathrm{p} = 0.043$), further 
supporting its potential relevance to AD progression. In addition, 
RAB37 ($\hat{\beta} = -0.048$, $\mathrm{p} = 0.005$) and GRSF1 ($\hat{\beta} = 
-0.042$, $\mathrm{p} = 0.043$) emerged as promising candidates for 
future investigation because of their reported roles in vesicle 
trafficking and mitochondrial function, 
respectively~\citep{he2025rab3,kim2019grsf1}. While these downstream 
analyses are exploratory, they illustrate that SIGNET can recover 
biologically meaningful proteins that would otherwise remain 
overlooked by WGCNA, and consequently may provide complementary 
biological insights and generating hypotheses for future AD biomarker 
studies.

\section{Discussion}
\label{sec:dis}

We propose SIGNET for module detection in co-expression networks 
constructed from high-dimensional, plasma proteomics data. By 
directly incorporating both positive and negative edges, SIGNET 
leverages the original correlation structure and avoids 
transformations that may distort negative associations. The method 
builds on spectral clustering for signed networks and incorporates 
silhouette-based criteria for selecting the number of modules.

Simulation studies indicate that SIGNET recovers modular structure 
reliably across a variety of settings. In standard scenarios with 
well-separated clusters, its performance is comparable to existing 
methods. In more challenging settings, including weaker signal, 
imbalanced module sizes, or heterogeneous edge weight 
distributions, SIGNET, particularly when using the silhouette-gap 
criterion, tends to provide more stable selections of the number of 
modules and competitive recovery of module assignments. The 
application to the VMAP plasma proteomics data further suggests that 
the identified modules using SIGNET are biologically meaningful. 
Moreover, these modules support the identification of hub proteins 
that either have established links to AD-relevant biology or 
represent exploratory candidates for future biomarker discovery. 

Several limitations of the present work suggest directions for 
future research. First, accurate selection of the number of clusters 
remains challenging in settings with substantial imbalance (in 
cluster structures) or weak signal, and no approach consistently 
recovers the true number of clusters across all scenarios. Future 
research is therefore needed to explore adaptive or ensemble methods 
that combine complementary selection criteria to improve the 
accuracy and robustness of module-number determination. Second, 
the hub-protein analysis in the present study was exploratory, and 
additional research is needed to validate the identified proteins 
and clarify their biological roles and potential involvement in 
AD~\citep{shi2021replication, whelan2019multiplex}. Third, the 
proposed framework relies on correlation-based network construction, 
which may be sensitive to noise, confounding, and estimation 
variability in high-dimensional settings. Future work will explore 
alternative association measures, including partial correlations and 
model-based network constructions, together with complementary 
strategies for module-number selection to further improve 
robustness of module detection. Finally, future studies are needed 
to characterize the roles of the identified modules and hub proteins 
in AD-related biological pathways and disease mechanisms, focusing 
on the molecular processes underlying AD 
pathogenesis~\citep{sweatt2019discovery, jones2024amultiplayer}.

\bibliographystyle{chicago}
\bibliography{refs}

@article{arbelaitz2013extensive,
title = {An extensive comparative study of cluster validity indices},
author = {Arbelaitz, Olatz and Gurrutxaga, Ibai and Muguerza, Javier and P\'{e}rez, Jes\'{u}s M. and Perona, I.},
journal = {Pattern Recognition},
volume = {46},
number = {1},
pages = {243--256},	
year = {2013}
}

@article{adegboye2025lcms,
title = {{LC-MS/MS} proteomics identifies plasma proteins related to cognition over 9-year follow-up},
author = {Adegboye, Hailey A. and Patterson, Khiry L. and Libby, Julia and Sun, Yunyi and Zhang, Panpan and Liu, Dandan and Robb, W. Hudson and Peterson, Amalia J. 
				and Cole, Keith R. and Arul, Albert B. and Oliver, Nekesa C. and Whitaker, Marsalas D. and Pechman, Kimberly R. and Dumitrescu, Logan and Bolton, Corey J. 
				and Blennow, Kaj and Zetterberg, Henrik and Hohman, Timothy J. and Robinson, Ren\~{a} A. S. and Jefferson, Angela L.},
journal = {Alzheimer's \& Dementia},
volume = {21},
number = {6},
pages = {e70276},
year = {2025}
}

@article{barabasi2004network,
  title     = {Network biology: understanding the cell's functional organization},
  author    = {Barab{\'a}si, Albert-L{\'a}szl{\'o} and Oltvai, Zolt{\'a}n N.},
  journal   = {Nature Reviews Genetics},
  volume    = {5},
  number    = {2},
  pages     = {101--113},
  year      = {2004}
}

@article{blondel2008fast,
title = {Fast unfolding of communities in large networks},
author = {Blondel, Vincent D. and Guillaume, Jean-Loup and Lambiotte, Renaud and Lefebvre, Etienne},
journal = {Journal of Statistical Mechanics: Theory and Experiment},
volume = {2008},
number = {10},
pages = {P10008},
year = {2008}
}

@article{botia2017anadditional,
title = {An additional k-means clustering step improves the biological features of {WGCNA} gene co-expression networks},
author = {Bot\'{i}a, Juan A. and Vandrovcova, Jana and Forabosco, Paola and Guelfi, Sebastian and D'Sa, Karishma and Hardy, John 
					and Lewis, Cathryn M. and Ryten, Mina and Weale, Michael E. and {The United Kingdom Brain Expression Consortium}},
journal = {BMC Systems Biology},
volume = {11},
pages = {47},
year = {2017}
}

@article{bullmore2009complex,
title = {Complex brain networks: graph theoretical analysis of structural and functional systems},
author = {Bullmore, Ed and Sporns, Olaf},
journal = {Nature Reviews Neuroscience},
volume = {10},
pages = {186--198},
year = {2009}
}

@article{chuang2007network,
title = {Network‐based classification of breast cancer metastasis},
author = {Chuang, Han‐Yu and Lee, Eunjung and Liu, Yu‐Tsueng and Lee, Doheon and Ideker, Trey},
journal = {Molecular Systems Biology},
volume = {3},
number = {1},
pages = {140},
year = {2007}
}

@manual{dai2019csuwgcna,
title = {{c}su{WGCNA}: a combination of signed and unsigned {WGCNA} to capture negative correlations},
author = {Dai, Rujia and Xia, Yan and Liu, Chunyu and Chen, Chao},
organization = {Central South University},
address = {Changsha, Hunan, China},
note = {BioRxiv preprint, available from \url{https://doi.org/10.1101/288225}},
year = {2019}
}

@article{doreian2009partitioning,
title = {Partitioning signed social networks},
author = {Doreian, P. and Mrvar, A.},
journal = {Social Networks},
volume = {31},
number = {1},
pages = {1--11},
year = {2009}
}

@article{esmailian2015community,
title = {Community detection in signed networks: {T}he role of negative ties in different scales},
author = {Esmailian, Pouya and Jalili, Mahdi},
journal = {Scientific Reports},
volume = {5},
pages = {14339},
year = {2015}
}

@book{fornito2016fundamentals,
title = {Fundamentals of Brain Network Analysis},
author = {Fornito, Alex and Zalesky, Andrew and Bullmore, Edward T.},
year = {2016},
publisher = {Academic Press},
addrss = {Amsterdam, Netherlands}
}

@article{gomez2009analysis,
title = {Analysis of community structure in networks of correlated data},
author = {G\'{o}mez, Sergio and Jensen, Pablo and Arenas, Alex},
journal = {Physical Review E},
volume = {80},
number = {1},
pages = {016114},
year = {2009},
publisher = {American Physical Society}
}

@article{guo2013plasma,
title = {Plasma proteomics for the identification of {A}lzheimer disease},
author = {Guo, Liang-Hao and Alexopoulos, Panagiotis and Wagenpfeil, Stefan and Kurz, Alexander and Perneczky, Robert
				and {The Alzheimer's Disease Neuroimaging Initiative}},
journal = {Alzheimer Disease \& Associated Disorders},
volume = {27},
number = {4},
pages = {337--342},
year = {2013}
}

@article{heo2025large,
title = {Large-scale plasma proteomic profiling unveils diagnostic biomarkers and pathways for {A}lzheimer’s disease},
author = {Heo, Gyujin and Xu, Ying and Wang, Erming and Ali, Muhammad and Oh, Hamilton Se-Hwee and Moran-Losada, Patricia and Anastasi, Federica and Escalante, Armand G. and Puerta, Raquel
					and Song, Soomin and Timsina, Jigyasha and Liu, Menghan and Western, Daniel and Gong, Katherine and Chen, Yike and Kohlfeld, Pat and Flynn, Allison and Thomas, Alvin G. and Lowery, Joseph 
					and Morris, John C. and Holtzman, David M. and Perlmutter, Joel S. and Schindler, Suzanne E. and Vilor-Tejedor, Natalia and Su\'{a}rez-Calvet, Marc and Garc\'{i}a-Gonz\'{a}lez, Pablo and Marqui\'{e}, Marta 
					and Fern\'{a}ndez, Maria Victoria and Boada, M. and Cano, Amanda and Ruiz, A. and Zhang, Bin and Bennett, David A. and Benzinger, Tammie and Wyss-Coray, Tony and Ibanez, Laura
					and Sung, Yun Ju and Cruchaga, Carlos},
journal = {Nature Aging},
volume = {5},
pages = {1114--1131},
year = {2025}
}

@article{hou2021kmodule,
title = {K-module algorithm: An additional step to improve the clustering results of {WGCNA} co-expression networks},
author = {Hou, Jie and Ye, Xiufen and Li, Chuanlong and Wang, Yixing},
journal = {Genes},
volume = {12},
pages = {87},
year = {2021}
}

@article{huang2025plasma,
title = {Plasma proteomic analysis identifies proteins and pathways related to {A}lzheimer's risk},
author = {Huang, Yen-Ning and Liu, Shiwei and Park, Tamina and Chaudhuri, Soumilee and Kuchenbecker, Lindsey A. and Carrasquillo, Minerva M. and Ertekin-Taner, N. and Bice, Paula J. and Zetterberg, Henrik 
					and Blennow, Kaj and Russ, Kristen and Dage, Jeffrey L. and Nudelman, Kelly N. H. and Cruchaga, Carlos and Brosch, Jared R. and Farlow, Martin R. and Clark, David G. and Mathew, Sunu 
					and Unverzagt, Frederick and Gao, Sujuan and Wang, Sophia and Apostolova, Liana G. and Wilcock, Donna M. and Foroud, Tatiana and Risacher, Shannon L. and Saykin, Andrew J. and Nho, Kwangsik},
journal = {Alzheimer's \& Dementia},
volume = {21},
number = {8},
pages = {e70579},
year = {2025}
}

@article{hubert1985comparing,
  title =	 {Comparing Partitions},
  author =	 {Hubert, Lawrence and Arabie, Phipps},
  journal =	 {Journal of Classification},
  volume =	 2,
  pages =	 {193--218},
  year =	 1985
}

@article{hye2006proteome,
title = {Proteome-based plasma biomarkers for {A}lzheimer's disease},
author = {Hye, A. and Lynham, S. and Thambisetty, M. and Causevic, M. and Campbell, J. and Byers, H. L. and Hooper, C. and Rijsdijk, F. and Tabrizi, S. J. and Banner, S. 
				and Shaw, C. E. and Foy, C. and Poppe, M. and Archer, N. and Hamilton, G.  and Powell, J. and Brown, R. G. and Sham, P. and Ward, M. and Lovestone, S.},
journal = {Brain},
volume = {129},
number = {11},
pages = {3042--3050},
year = {2006}
}

@article{jefferson2016vmap,
title = {The {V}anderbilt {M}emory \& {A}ging {P}roject: {S}tudy design and baseline cohort overview},
author = {Jefferson, A. L. and Gifford, K. A. and Acosta, L. M. and Bell, S. P. and Donahue, M. J. and Davis, L. T.
				and Gottlieb, J. and Gupta, D. K. and Hohman, T. J. and Lane, E. M. and Libon, D. J. and Mendes, L. A.
				and Niswender, K. and Pechman, K. R. and Rane, S. and Ruberg, F. L. and Su, Y. R. and Zetterberg, H.
				and Liu, D.},
journal = {Journal of Alzheimer's Disease},
volume = {52},
number = {2},
pages = {539--559},
year = {2016}
}

@article{jefferson2017lower,
title = {Lower cardiac index levels relate to lower cerebral blood flow in older adults},
author = {Jefferson, A. L. and Liu, D. and Gupta, D. K. and Pechman, K. R. and Watchmaker, J. M. and Gordon, E. A. and Rane, S. and Bell, S. P. and Mendes, L. A.
				and Davis, L. T. and Gifford, K. A. and Hohman, T. J. and Wang, T. J. and Donahue, M. J.},
journal = {Neurology},
volume = {89},
number = {23},
pages = {2327--2334},
year = {2017}
}

@article{jiang2022large,
title = {Large-scale plasma proteomic profiling identifies a high-performance biomarker panel for {A}lzheimer's disease screening and staging},
author = {Jiang, Yuanbing and Zhou, Xiaopu and Ip, Fanny C. and Chan, Philip and Chen, Yu and Lai, Nicole C.H. and Cheung, Kit and Lo, Ronnie M.N. and Tong, Estella P.S. 
				and Wong, Bonnie W.Y. and Chan, Andrew L.T. and Mok, Vincent C.T. and Kwok, Timothy C.Y. and Mok, Kin Y. and Hardy, John and Zetterberg, Henrik 
				and Fu, Amy K.Y. and Ip, Nancy Y.},
journal = {Alzheimer's \& Dementia},
volume = {18},
number = {1},
pages = {88--102},
year = {2022}
}

@article{kresge2018subclinical,
title = {Subclinical compromise in cardiac strain relates to lower cognitive performances in older adults},
author = {Kresge, H. A. and Khan, O. A. and Wagener, M. A. and Liu, D. and Terry, J. G. and Nair, S. and Cambronero, F. E. and Gifford, K. A. and Osborn, K. E.
				and Hohman, T. J. and Pechman, K. R. and Bell, S. P. and Wang, T. J. and Carr, J. J. and Jefferson, A. L.},
journal = {Journal of the American Heart Association},
volume = {7},
number = {4},
pages = {e007562},
year = {2018}
}

@inproceedings{kunegis2010spectral,
title = {Spectral analysis of signed graphs for clustering, prediction and visualization},
booktitle = {Proceedings of the 2010 SIAM International Conference on Data Mining (SDM 2010)},
editor = {Parthasarathy, Srinivasan and Liu, Bing and Goethals, Bart and Pei, Jian and Kamath, Chandrika},
author = {Kunegis, J\'{e}r\^{o}me and Schmidt, Stephan and Lommatzsch, Andreas and Lerner, J\"{u}rgen and De Luca, W. Ernesto and Albayrak, Sahin},
pages = {559--570},
year = {2010},
organization = {SIAM},
location = {Columbus, OH, USA},
publisher = {SIAM},
address = {Philadelphia, PA, USA}
}

@article{langfelder2007eigengene,
title = {Eigengene networks for studying the relationships between co-expression modules},
author = {Langfelder, Peter and Horvath, Steve},
journal = {BMC Systems Biology},
volume = {1},
number = {1},
pages = {54},
year = {2007},
}

@article{langfelder2008wgcna,
title = {{WGCNA}: {A}n {R} package for weighted correlation network analysis},
author = {Langfelder, P. and Horvath, S.},
journal = {BMC Bioinformatics},
volume = {9},
pages = {559},
year = {2008}
}

@inproceedings{liu2003acomparative,
title = {A comparative study of several cluster number selection criteria},
booktitle = {Proceedings of the 4th International Conference on Intelligent Data Engineering and Automated Learning (IDEAL 2003)}, 
editor = {Liu, J. and Cheung, Yiu-Ming and Yin, H.},
author = {Hu, X. and Xu, L.},
pages = {195--202},
year = {2003},
organization = {Hong Kong Baptist University},
location = {Hong Kong, China},
publisher = {Springer},
address = {Berlin, Heidelberg, Germany}
}

@inproceedings{liu2010understanding,
  title = {Understanding of internal clustering validation
                  measures},
  booktitle = {Proceedings of the 10th IEEE International
                  Conference on Data Mining (ICDM 2010)},
  editor =	 {Webb, G. I. and Liu, B. and Zhang, C. and Gunopulos,
                  D. and Wu, X.},
  author =	 {Liu, Yanchi and Li, Zhongmou and Xiong, Hui and Gao,
                  Xuedong and Wu, Junjie},
  pages =	 {911--916},
  year =	 {2010},
  location =	 {Sydney, NSW, Australia},
  publisher =	 {IEEE Conference Publishing Services},
  address =	 {Los Alamitos, CA, USA},
   organization = {IEEE}
}

@inproceedings{macqueen1967some,
title = {Some methods for classification and analysis of multivariate observations},
booktitle = {Proceedings of the Fifth Berkeley Symposium on Mathematical Statistics and Probability},
editor = {Le Cam, L. M. and Neyman, J.},
author = {MacQueen, J.}, 
volume = {1},
pages = {281--297},
year = {1967},
organization = {University of California, Berkeley},
location = {Berkeley, CA, USA},
publisher = {University of California Press},
address = {Oakland, CA, USA},
}

@article{melo2024reassessing,
title = {Reassessing the modularity of gene co-expression networks using the stochastic block model},
author = {Melo, Diogo and Pallares, Luisa F. and Ayroles, Julien F.},
journal = {PLoS Computational Biology},
volume = {20},
number = {7},
pages = {e1012300},
year = {2024}
}

@inproceedings{ng2002spectral,
title = {On spectral clustering: {A}nalysis and an algorithm},
author = {Ng, Andrew Y. and Jordan, Michael I. and Weiss, Yair},
organization = {University of California, Berkeley},
booktitle = {Proceedings of the 15th International Conference on Neural Information Processing Systems (NIPS'01)},
editor = {Dietterich, T. G.  and Becker, S. and Ghahramani, Z.},
pages = {849--856},
year = {2002},
publisher = {MIT Press},
address =	 {Cambridge, MA}
}

@article{osborn2019cerebrospinalfluid,
title = {Cerebrospinal fluid and plasma neurofilament light relate to abnormal cognition},
author = {Osborn, K. E. and Khan, O. A. and Kresge, H. A. and Bown, C. W. and Liu, D. and Moore, E. E. and Gifford, K. A.
				and Acosta, L. M. Y. and Bell, S. P. and Hohman, T. J. and Blennow, K. and Zetterberg, H. and Jefferson, A. L.},
journal = {Alzheimer's \& Dementia},
volume = {11},
pages = {700--709},
year = {2019}
}

@article{ouyang2020clique,
title = {Clique-based method for social network clustering},
author = {Ouyang, G. and Dey, D. K. and Zhang, P.},
journal = {Journal of Classification},
volume = {37},
pages = {254--274},
year = {2020}
}

@article{rousseeuw1987silhouettes,
title = {Silhouettes: {A} graphical aid to the interpretation and validation of cluster analysis},
author = {Rousseeuw, Peter J.},
journal = {Journal of Computational and Applied Mathematics},
volume = {20},
pages = {53--65},
year = {1987}
}

@article{ruan2010ageneral,
title = {A general co-expression network-based approach to gene expression analysis: {C}omparison and applications},
author = {Ruan, J. and Dean, A. K. and Zhang, W.},
journal = {BMC Systems Biology},
volume = {4},
pages = {8},
year = {2010}
}

@article{shi2019discovery,
title = {Discovery and validation of plasma proteomic biomarkers relating to brain amyloid burden by {SOMAscan} assay},
author = {Shi, Liu and Westwood, Sarah and Baird, Alison L. and Winchester, Laura and Dobricic, Valerija and Kilpert, Fabian and Hong, Shengjun and Franke, Andre and Hye, Abdul and Ashton, Nicholas J. 
					and Morgan, Angharad R. and Bos, Isabelle and Vos, Stephanie J. B. and Buckley, Noel J. and Kate, Mara ten and Scheltens, Philip and Vandenberghe, Rik and Gabel, Silvy and Meersmans, Karen 
					and Engelborghs, Sebastiaan and De Roeck, Ellen E. and Sleegers, Kristel and Frisoni, Giovanni B. and Blin, Olivier and Richardson, Jill C. and Bordet, R. and Molinuevo, J. L. and Rami, Lorena 
					and Wallin, Anders and Kettunen, Petronella and Tsolaki, Magda and Verhey, Frans and Lleó, Alberto and Alcolea, Daniel and Popp, Julius and Peyratout, Gwendoline and Martinez-Lage, Pablo 
					and Tainta, Mikel and Johannsen, Peter and Teunissen, Charlotte E. and Freund-Levi, Yvonne and Fr\"{o}lich, Lutz and Legido-Quigley, Cristina and Barkhof, Frederik and Blennow, Kaj 
					and Zetterberg, Henrik and Baker, Susan and Morgan, B. Paul and Streffer, Johannes and Visser, Pieter Jelle and Bertram, Lars and Lovestone, Simon and Nevado-Holgado, Alejo J.},
journal = {Alzheimer's \& Dementia},
volume = {15},
number = {11},
pages = {1478--1488},
year = {2019}
}

@article{shi2021replication,
title = {Replication study of plasma proteins relating to {A}lzheimer's pathology},
author = {Shi, Liu and Winchester, Laura M. and Westwood, Sarah and Baird, Alison L. and Anand, Sneha N. and Buckley, Noel J and Hye, Abdul and Ashton, Nicholas J. and Bos, Isabelle and Vos, Stephanie J. B. 
					and Kate, Mara ten and Scheltens, Philip and Teunissen, Charlotte E. and Vandenberghe, Rik and Gabel, Silvy and Meersmans, Karen and Engelborghs, Sebastiaan and De Roeck, Ellen E. and Sleegers, Kristel 
					and Frisoni, Giovanni B. and Blin, Olivier and Richardson, Jill C. and Bordet, Régis and Molinuevo, José L. and Rami, Lorena and Wallin, Anders and Kettunen, Petronella and Tsolaki, Magda and Verhey, Frans 
					and Ll\'{e}o, Alberto and Sala, Isabel and Popp, Julius and Peyratout, Gwendoline and Martinez-Lage, Pablo and Tainta, Mikel and Johannsen, Peter and Freund-Levi, Yvonne and Frölich, Lutz and Dobricic, Valerija 
					and Legido-Quigley, Cristina and Barkhof, Frederik and Andreasson, Ulf and Blennow, Kaj and Zetterberg, Henrik and Streffer, Johannes and Lill, Christina M. and Bertram, Lars and Visser, Pieter Jelle and 
					Kolb, Hartmuth C. and Narayan, Vaibhav A. and Lovestone, Simon and Nevado-Holgado, Alejo J.},
journal = {Alzheimer's \& Dementia},
volume = {17},
number = {9},
pages = {1452--1464},
year = {2021}
}

@article{singlan2025anew,
title = {A new similarity based adapted {L}ouvain algorithm ({SIMBA}) for active module identification in p-value attributed biological networks}, 
author = {Singlan, N. and Choucha, F. A. and Pasquier, C.},
journal= {Scientific Reports},
volume = {15},
pages = {11360},
year = {2025}
}

@article{sporns2016modular,
title = {Modular Brain Networks}, 
author = {Sporns, Olaf and Betzel, Richard F.},
journal= {Annual Review of Psychology},
volume = {67},
pages = {613-640},
year = {2016}
}

@article{stelzl2005ahuman,
title = {A human protein-protein interaction network: {A} resource for annotating the proteome},
author = {Stelzl, Ulrich and Worm, Uwe and Lalowski, Maciej and Haenig, Christian and Brembeck, Felix H. and Goehler, Heike and Stroedicke, Martin and Zenkner, Martina and Schoenherr, Anke 
					and Koeppen, Susanne and Timm, Jan and Mintzlaff, Sascha and Abraham, Claudia and Bock, Nicole and Kietzmann, Silvia and Goedde, Astrid and Toks\"{o}z, Engin and Droege, Anja 
					and Krobitsch, Sylvia and Korn, Bernhard and Birchmeier, Walter and Lehrach, Hans and Wanker, Erich E.},
journal = {Cell},
volume = {122},
number = {6},
pages = {957--968},
year = {2005}
}

@article{strelnikova2025blood,
title = {Blood plasma proteomic markers of {A}lzheimer's disease, current status and application prospects},
author = {Strelnikova, Polina A. and Zakharova, Natalia V. and Kononikhin, Alexey S. and Bugrova, Anna E. and Indeykina, Maria I. and Mitkevich, Vladimir A. and Makarov, Alexander A. 
				and Nikolaev, Evgeny N.},
journal = {Expert Review of Proteomics},
volume = {22},
number = {1},
pages = {11--18},
year = {2025}
}

@manual{teng2025when,
title = {When does the silhouette score work? {A} comprehensive study in network clustering},
author = {Teng, Zongyue and Yan, Jun and Liu, Dandan and Zhang, Panpan},
organization = {Vanderbilt University Medical Center},
address = {Nashville, TN, USA},
note = {ArXiv preprint, available from \url{https://arxiv.org/abs/2512.24841}},
year = {2025}
}

@article{tokuoka2024plasma,
title = {Plasma proteomics and lipidomics facilitate elucidation of the link between {A}lzheimer's disease development and vessel wall fragility},
author = {Tokuoka, Suzumi M. and Hamano, Fumie and Kobayashi, Ayako and Adachi, Shungo and Andou, Tomohiro and Natsume, Tohru and Oda, Yoshiya},
journal = {Scientific Reports},
volume = {14},
pages = {19901},
year = {2024}
}

@article{traag2009community,
title = {Community detection in networks with positive and negative links},
author = {Traag, V. A. and Bruggeman, Jeroen},
journal = {Physical Review E},
volume = {80},
number = {3},
pages = {036115},
year = {2009}
}

@article{von2007atutorial,
title = {A tutorial on spectral clustering},
author = {{von Luxburg}, Ulrike},
journal = {Statistics and Computing},
volume = {17},
pages = {395--416},
year = {2007}
}

@article{wang2014improving,
title = {Improving the sensitivity of sample clustering by leveraging gene co-expression networks in variable selection},
author = {Wang, Zixing and San Lucas, F. Anthony and Qiu, Peng and Liu, Yin},
journal = {BMC Bioinformatics},
volume = {15},
pages = {153},
year = {2014}
}

@book{wasserman1994social, 
title = {Social Network Analysis: Methods and Applications}, 
author = {Wasserman, Stanley and Faust, Katherine}, 
publisher = {Cambridge University Press}, 
year = {1994}, 
address = {New York, NY, USA}
}

@article{yeger2015human,
title = {Human protein interaction networks across tissues and diseases},
author = {Yeger-Lotem, Esti and Sharan, Roded},
journal = {Frontiers in Genetics},
volume = {6},
pages = {257},
year = {2015}
}

@article{zeng2010maximization,
title = {Maximization of negative correlations in time-course gene expression data for enhancing understanding of molecular pathways},
author = {Zeng, Tao and Li, Jinyan},
journal = {Nucleic Acids Research},
volume = {38},
number = {1},
pages = {e1},
year = {2010}
}

@article{zhang2018integrated,
title = {Integrated proteomics and network analysis identifies protein hubs and network alterations in {A}lzheimer’s disease},
author = {Zhang, Qi and Ma, Cheng and Gearing, M. and Wang, P. G. and Chin, L.-S. and Li, L.},
journal = {Acta Neuropathologica Communications},
volume = {6},
pages = {19},
year = {2018}
}

@article{adegboye2026plasma,
	title = {Plasma von {Willebrand} {Factor} and {ADAMTS13} interact with {APOE}‐$\varepsilon$4 in predicting longitudinal brain atrophy and cognitive decline over a 9‐year follow‐up},
    author = {Adegboye, Hailey A. and Sun, Yunyi and Zhang, Panpan and Liu, Dandan and Khan, Omair A. and Tanriverdi, Kahraman and Risitano, Antonina and Libby, Julia and Patterson, Khiry L. and Arul, Albert B. and Oliver, Nekesa C. and Whitaker, Marsalas D. and Janve, Vaibhav A. and Dumitrescu, Logan C. and Pechman, Kimberly R. and Shashikumar, Niranjana and Bolton, Corey J. and Davis, L. Taylor and Landman, Bennett A. and Freedman, Jane E. and Robinson, Ren\~{a} A. S. and Hohman, Timothy J. and Jefferson, Angela L.},
	journal = {Journal of the American Heart Association},
	volume = {15},
	number = {9},
	pages = {e043186},
	year = {2026},
}

@article{ashburner2000gene,
	title = {Gene {Ontology}: {T}ool for the unification of biology},
	author = {Ashburner, Michael and Ball, Catherine A. and Blake, Judith A. and Botstein, David and Butler, Heather and Cherry, J. Michael and Davis, Allan P. and Dolinski, Kara and Dwight, Selina S. and Eppig, Janan T. and Harris, Midori A. and Hill, David P. and Issel-Tarver, Laurie and Kasarskis, Andrew and Lewis, Suzanna and Matese, John C. and Richardson, Joel E. and Ringwald, Martin and Rubin, Gerald M. and Sherlock, Gavin},
	journal = {Nature Genetics},
	volume = {25},
	number = {1},
	pages = {25--29},	
	year = {2000}
}

@article{consortium2025thegene,
	title = {The {Gene} {Ontology} knowledgebase in 2026},
	journal = {Nucleic Acids Research},
	author = {{The Gene Ontology Consortium}},
	volume = {54},
	number = {D1},
	pages = {D1779--D1792},
	year = {2025},
}

@article{jones2024amultiplayer,
title = {A multilayer network analysis of {Alzheimer}'s disease pathogenesis: {Roles} for p-tau, synaptic peptides, and physical activity},
author = {Jones, Andrea A. and Ramos-Miguel, Alfredo and Gicas, Kristina M. and Petyuk, Vladislav A. and Leurgans, Sue E. and De Jager, Philip L. and Schneider, Julie A. and Bennett, David A. and Honer, William G. and Casaletto, Kaitlin B.},
journal = {Alzheimer's \& Dementia},
volume = {20},
number = {11},
pages = {8012--8027},
year = {2024}
}

@article{sweatt2019discovery,
	title = {Discovery of distinct immune phenotypes using machine learning in pulmonary arterial hypertension},
	author = {Sweatt, Andrew J. and Hedlin, Haley K. and Balasubramanian, Vidhya and Hsi, Andrew and Blum, Lisa K. and Robinson, William H. and Haddad, Francois and Hickey, Peter M. and Condliffe, Robin and Lawrie, Allan and Nicolls, Mark R. and Rabinovitch, Marlene and Khatri, Purvesh and Zamanian, Roham T.},
	journal = {Circulation Research},
	volume = {124},
	number = {6},
	pages = {904--919},
	year = {2019},
}

@article{whelan2019multiplex,
	title = {Multiplex proteomics identifies novel {CSF} and plasma biomarkers of early {Alzheimer}’s disease},
	author = {Whelan, Christopher D. and Mattsson, Niklas and Nagle, Michael W. and Vijayaraghavan, Swetha and Hyde, Craig and Janelidze, Shorena and Stomrud, Erik and Lee, Julie and Fitz, Lori and Samad, Tarek A. and Ramaswamy, Gayathri and Margolin, Richard A. and Malarstig, Anders and Hansson, Oskar},
	journal = {Acta Neuropathologica Communications},
	volume = {7},
	number = {1},
	pages = {169},
	year = {2019},
}

@article{zhang2005general,
	title = {A general framework for weighted gene co-expression network analysis},
	author = {Zhang, Bin and Horvath, Steve},
	journal = {Statistical Applications in Genetics and Molecular Biology},
	volume = {4},
	number = {1},
	pages = {Article 17},
	year = {2005},
}

@article{zhang2024recent,
	title = {Recent advances in {Alzheimer}’s disease: {M}echanisms, clinical trials and new drug development strategies},
	author = {Zhang, Jifa and Zhang, Yinglu and Wang, Jiaxing and Xia, Yilin and Zhang, Jiaxian and Chen, Lei},
	journal = {Signal Transduction and Targeted Therapy},
	volume = {9},
	number = {1},
	pages = {211},
	year = {2024},
}

@article{li2023cntn1,
	title = {{CNTN1} aggravates neuroinflammation and triggers cognitive deficits in male mice by boosting crosstalk between microglia and astrocytes},
	author = {Li, S.-J. and Ma, M.-H. and Li, J.-M. and Lu, X.-Y. and Lu, C.-B. and Zhou, S.-F. and Zhang, L.-X. and Li, M.-Q. and Shao, T.-Z. and Bai, S.-P. and Yan, X.-X. and Li, F. and Li, C.-Q.},
	journal = {Aging and Disease},
	volume = {14},
	number = {5},
	pages = {1853--1869},
	year = {2023},
}

@article{larrayoz2017adrenomedullin,
	title = {Adrenomedullin contributes to age-related memory loss in mice and is elevated in aging human brains},
	author = {Larrayoz, Ignacio M. and Ferrero, Hilda and Martisova, Eva and Gil-Bea, Francisco J. and Ram\'{i}rez, María J. and Mart\'{i}nez, Alfredo},
	journal = {Frontiers in Molecular Neuroscience},
	volume = {10},
	pages = {384},
	year = {2017}
}

@article{baloni2020metabolic,
	title = {Metabolic network analysis reveals altered bile acid synthesis and metabolism in {A}lzheimer's disease},
	author = {Baloni, P. and Funk, C. C. and Yan, J. and Yurkovich, J. T. and Kueider-Paisley, A. and Nho, K. and Heinken, A. and Jia, W. and Mahmoudiandehkordi, S. and
			Louie, G. and Saykin, A. J. and Arnold, M. and Kastenm\"{u}ller, G. and Griffiths, W. J. and Thiele, I. and {Alzheimer's Disease Metabolomics Consortium} and
			Kaddurah-Daouk, R. and Price, N. D.},
	journal = {Cell Reports Medicine},
	volume = {1},
	number = {8},
	pages = {100138},
	year = {2020}
}

@article{vilkaite2024integrating,
	title = {Integrating amyloid and tau imaging with proteomics and genomics in {A}lzheimer's disease},
	author = {Vilkaite, G. and Vogel, J. and Mattsson-Carlgren, N.},
	journal = {Cell Reports Medicine},
	volume = {5},
	number = {9},
	pages = {101735},
	year = {2024}
}

@article{he2025rab3,
	title = {The {Rab3} family proteins in age-related neurodegeneration: {U}nraveling molecular pathways and potential therapeutic targets},
	author = {He, Haijun and Ai, Ruixue and Fang, Evandro Fei and Palikaras, Konstantinos},
	journal = {npj Aging},
	volume = {11},
	number = {1},
	pages = {64},
	year = {2025}
}

@article{kim2019grsf1,
	title = {{GRSF1} is an age-related regulator of senescence},
	author = {Kim, Su-Jeong and Chun, Maria and Wan, Junxiang and Lee, Changhan and Yen, Kelvin and Cohen, Pinchas},
	journal = {Scientific Reports},
	volume = {9},
	number = {1},
	pages = {5546},
	year = {2019}
}



\begin{algorithm}[htbp]
	\caption{Signed Network Spectral Clustering (SIGNET).}
	\label{alg:signet}
	\begin{algorithmic}[1]
		\Require Adjacency matrix $\bm{A}$; Set of candidate cluster 
		numbers $\mathcal{K}$
		\Ensure Cluster assignment $\bm{z}_{k_{\mathrm{opt}}}$
		\State Compute weighted degree (strength) matrix $\bm{D}$ 
		with $d_{ii}=\sum_{j=1}^n |a_{ij}|$
		\State Compute signed Laplacian $\bm{L} \gets \bm{D}-\bm{A}$
		\State Compute normalized Laplacian $\bm{L}_{\text{norm}} 
		\gets \bm{D}^{-1/2}\bm{L}\bm{D}^{-1/2}$
		\State Compute eigenpairs $(\lambda_i,\bm{u}_i)$ of 
		$\bm{L}_\text{norm}$ 
		and order 
		$\lambda_{(1)} \le \lambda_{(2)} \le \cdots \le 
		\lambda_{(n)}$ with eigenvectors $\bm{u}_{(1)}, 
		\bm{u}_{(2)}, \ldots, \bm{u}_{(n)}$
		
		\For{each $k \in \mathcal{K}$}
		\State Form $\bm{U}_k \gets 
		[\bm{u}_{(1)},\ldots,\bm{u}_{(k)}]\in\mathbb{R}^{n\times k}$
		\State Row-wise normalize: $(\bm{Y})_{i\cdot} \gets 
		\bm{U}_{k,i\cdot}\big/\|\bm{U}_{k,i\cdot}\|_2$ for 
		$i=1,\ldots,n$
		\State Apply $k$-means to the rows of $\bm{Y}$ to obtain 
		labels $\bm{z}_k$
		\State Compute node-level silhouette score $s(i)$ 
		conditional on $\bm{z}_k$
		\State Compute average silhouette score $S(k) 
		\gets \sum_{i=1}^{n} s(i) \big/ n$
		\EndFor
		
		\State Select $k_{\mathrm{opt}} \gets \arg\max_{k \in 
			\mathcal{K}} S(k)$
		\State Output the corresponding labels 
		$\bm{z}_{k_{\mathrm{opt}}}$
	\end{algorithmic}
\end{algorithm}

\begin{table}[htbp]
	\caption{Approaches included in the primary simulation 
		comparison.}
	\label{tab:methods}
	\begin{tabular}{lll}
		\toprule
		Approach & Treatment of Signed Edges
		& Module Number Determination \\
		\midrule
		SIGNET (Eigen-gap)
		& Retained directly
		& Eigen-gap heuristic \\
		SIGNET (Silhouette-max)
		& Retained directly
		& Maximum average silhouette score \\
		SIGNET (Silhouette-gap)
		& Retained directly
		& Silhouette gap criterion \\
		WGCNA (Signed)
		& Mapped to a nonnegative adjacency
		& Dynamic tree cutting \\
		Spinglass
		& Retained directly
		& Modularity-based optimization \\
		\bottomrule
	\end{tabular}
\end{table}

\begin{table}[htbp]
	\caption{Mean, standard deviation (SD), and maximum (Max) 
		computation time (in seconds) for each method across all 
		simulations.}
	\label{tab:time}
	\begin{tabular}{lrrr}
		\toprule
		Method & Mean & SD & Max \\ 
		\hline
		SIGNET (Eigen-gap) & 19.90 & 6.35 & 39.88 \\ 
		SIGNET (Silhouette Max) & 650.04 & 124.32 & 952.22 \\ 
		SIGNET (Silhouette Gap) & 650.35 & 124.24 & 953.38 \\ 
		Spinglass & 2776.05 & 1730.03 & 25007.43 \\ 
		WGCNA (Signed) & 3.33 & 1.20 & 10.04 \\ 
		\bottomrule
	\end{tabular}
\end{table}

\begin{table}[htbp]
	\caption{Demographic characteristics of VMAP participants.}
	\label{tab:vmap}
	\begin{tabular}{l r r}
		\toprule
		Variable & \multicolumn{2}{r}{Statistics ($n = 749$)} \\
		\midrule
		\multirow{3}{*}{Diagnosis} & NC & $629$ \\
		& MCI & $120$ \\
		\midrule
		Age & \multicolumn{2}{r}{$66.92 \pm 9.12$} (in years) \\
		\midrule
		\multirow{2}{*}{Sex} & Male & $46.7 \%$ \\
		& Female & $53.3 \%$ \\
		\midrule
		\multirow{2}{*}{Race/Ethnicity} & Non-Hispanic White 
		& $80.0 \%$ \\
		& Others & $20.0 \%$ \\
		\midrule
		Education & \multicolumn{2}{r}{$16.43 \pm 2.69$} (in years) 
		\\
		\midrule
		\multirow{2}{*}{ApoE-$\varepsilon$4 carrier} & Positive 
		& $35.2 \%$  \\
		& Negative &  $64.8 \%$\\
		\bottomrule
	\end{tabular}
	
	\vspace{1mm} \parbox{\linewidth}{\footnotesize Abbreviations: 
		NC, normal cognition; MCI, mild cognitive impairment; 
		ApoE-$\varepsilon$4, apolipoprotein E $\varepsilon$4.}
\end{table}

\begin{table}[htbp]
	\caption{Overlap between WGCNA modules and SIGNET (sil-gap) 
	modules. 
		Proteins with the WGCNA grey module do not form a 
		WGCNA-selected 
		module.}
	\label{tab:overlap}
	\begin{tabular}{cccccccccccccc}
		\toprule
		& \multicolumn{12}{c}{SIGNET (Sil-Gap) Module} & \\
		\cmidrule{2-13}
		WGCNA module & M1 & M2 & M3 & M4 & M5 & M6 & M7 & M8 & M9 & 
		M10 & M11 & M12 & WGCNA module size \\
		\midrule
		Grey &  & 64 & 113 & 90 & 64 & 15 & 125 & 63 & 168 & 67 & 
		133 & 179 & 1,081 \\ 
		Turquoise & 505 & 22 & 8 & 6 & 43 & 57 & 6 & 12 & 30 & 17 & 
		6 & 11 & 723 \\ 
		Blue &  & 4 & 20 & 88 &  & 1 & 46 & 123 & 1 & 22 & 4 
		& 24 & 333 \\ 
		Brown & 57 & 6 &  & 1 & 6 & 7 & 1 & 3 & 6 &  &  & 1 & 88 \\ 
		Yellow &  & 1 &  &  &  & 56 & 1 & 1 &  &  &  &  & 59 
		\\ 
		Green &  & 2 &  &  &  & 33 &  &  &  &  &  &  & 35 \\ 
		Red &  & 29 &  &  &  &  &  &  &  &  &  &  & 29 \\ 
		Black &  & 1 &  &  & 28 &  &  &  &  &  &  &  & 29 \\ 
		Pink &  &  &  &  &  & 25 &  &  &  &  &  &  & 25 \\ 
		Magenta & 13 &  &  &  &  & 1 &  & 3 &  & 1 &  & 1 & 19 \\ 
		Purple &  &  & 3 &  &  &  &  &  &  &  & 12 & 3 & 18 \\ 
		Green yellow &  &  & 13 &  &  & 1 &  & 2 & 2 &  &  &  & 18 
		\\ 
		\midrule
		SIGNET module size & 575 & 129 & 157 & 185 & 141 & 196 & 179 
		& 207 & 207 & 107 & 155 & 219 & 2,457 \\ 
		\bottomrule
	\end{tabular}
\end{table}

\begin{table}[tbp]
	\caption{A subset of SIGNET-identified hub proteins that were 
	not 
		selected as hub proteins by WGCNA. The regression estimates, 
		95\% 
		confidence intervals (CIs), and p-values for the 
		associations 
		between individual proteins and the episodic memory 
		composite are 
		presented.}
	\label{tab:hub}
	\begin{tabular}{lccccc}
		\toprule
		Protein & SIGNET module & Negative links (\%) & Estimate & 
		$95\%$ CI & p-value\\
		\midrule
		ACY1 & M2 & $19.3$ & $0.000$ & $(-0.068, 0.068)$ & $1.000$ \\
		SCLY & M2 & $14.6$ & $-0.044$ & $(-0.129, 0.041)$ & $0.309$ 
		\\
		GSTA1 & M2 & $14.1$ & $-0.004$ & $(-0.047, 0.039)$ & $0.848$ 
		\\
		GRSF1 & M5 & $13.6$ & $-0.042$ & $(-0.082, -0.001)$ & 
		$\textbf{0.043}$ \\
		RAB37 & M5 & $11.8$ & $-0.048$ & $(-0.082, -0.015)$ & 
		$\textbf{0.005}$ \\
		OPLAH & M5 & $11.5$ & $-0.104$ & $(-0.167, -0.040)$ & 
		$\textbf{0.001}$ \\
		PSMG3 & M6 & $12.9$ & $-0.060$ & $(-0.126, 0.006)$ & $0.073$ 
		\\
		AKR1C4 & M9 & $21.8$ & $-0.031$ & $(-0.074, 0.012)$ & 
		$0.154$ \\
		ADM & M10 & $14.2$ & $-0.062$ & $(-0.121, -0.002)$ & 
		$\textbf{0.043}$ 
		\\
		ADAMTS15 & M10 & $13.1$ & $0.013$ & $(-0.039, 0.066)$ & 
		$0.620$ \\
		CNTN1 & M12 & $16.7$ & $0.100$ & $(-0.037, 0.236)$ & $0.154$ 
		\\
		NOTCH3 & M12 & $13.4$ & $-0.053$ & $(-0.158, 0.052)$ & 
		$0.320$ \\
		MCAM & M12 & $12.9$ & $-0.039$ & $(-0.160, 0.082)$ & $0.526$ 
		\\
		NTRK3 & M12 & $11.9$ & $-0.022$ & $(-0.178, 0.134)$ & 
		$0.784$ \\
		\bottomrule
	\end{tabular}
\end{table} 

\clearpage

\end{document}